# Spatial Precedent as Generative Resource: A Retrieval and Adaptation Framework for Residential Floor Plan Design: Camilo Cruz Gambardella 1, Wanchao Su 1, Victor Calixto 1

Camilo Cruz Gambardella[1], Wanchao Su[2], Victor Calixto[3], Duncan Maxwell[4]

[1,2,3,4]Monash University

[1]camilo.cruzgambardella@monash.edu, [2]wanchao.su@monash.edu, [3]victor.calixto@monash.edu, [4]duncan.maxwell@monash.edu

**Abstract.** Generative models for floor plan design are becoming more capable of synthesising layouts from scratch, obscuring the connection between computational output and the design knowledge black-boxed in their weights. This paper presents a framework that instead makes the RPLAN corpus of 80,000 human-designed residential floor plans accessible as a generative resource. Each plan is encoded through a 64-dimensional descriptor combining a Fourier boundary signature, entrance geometry, and room composition. Given an input boundary, nearest-neighbour search returns similar precedents; the selected plan is fitted to the boundary by similarity alignment and as-rigid-as-possible (ARAP) deformation, then a geometry-aware refinement stage corrects residual defects under an invariant guard that precludes regressions, using a vision-language model only for paired-preference judgment. On 100 RPLAN plans the pipeline achieves a mean adaptation score of 0.883 (90 at or above 0.80; entrance alignment correct in 99). The approach keeps the precedent connection legible and the designer in a curatorial role.

**Keywords.** Precedent-based design, floor plan retrieval, geometric adaptation, case-based reasoning, human-AI collaboration.

## Introduction

Computational floor plan generation has advanced rapidly, driven by large annotated datasets and generative architectures. Graph2Plan (Hu et al., 2020), House-GAN (Nauata et al., 2020), and HouseDiffusion (Shabani et al., 2023) — spanning graph neural networks, relational GANs, and diffusion — exemplify a synthesis paradigm: models trained to produce layouts from constraint specifications, with design knowledge encoded implicitly in learned weights.

This paradigm yields impressive results but carries a structural limitation: plans produced by synthesis offer limited traceability. The relationship between a generated output and specific precedents is dissolved in learning, so a designer cannot readily ask which existing buildings a proposal resembles, or why. The output arrives as a proposal without lineage, severed from the human judgment that informed the training data.

This raises a question of design epistemology, beyond machine-learning interpretability: architectural knowledge has historically been transmitted through precedent, and encoding it statistically rather than preserving its case structure costs the designer access to the precedent itself, and with it a critical dimension of evaluative judgment.

This paper takes a different position. Rather than training a model to synthesise plans, it makes a large corpus of human-designed plans directly accessible for retrieval and reuse, preserving legible connections between retrieved precedent and proposed alternative. The framework has two main sub-objectives:

**SO1** (retrieval quality): Can descriptor-based search return geometrically and programmatically coherent precedents at interactive speed? Evaluated through retrieval distance distribution across 100 RPLAN queries and end-to-end latency on standard hardware.

**SO2** (adaptation fidelity): Can retrieved plans be geometrically fitted to novel boundaries while preserving room proportions and entrance alignment? Evaluated through a composite score across 100 adapted plans.

Together these frame the central question: whether precedent-based retrieval and adaptation can constitute a genuine design operation — one that augments rather than supplants the designer's judgment, with legible connections to the precedents that ground it. A third sub-objective (SO3), designer utility, is deferred to future work.

## Background and Related Work

Precedent-based design rests on the premise that architectural knowledge is transmitted through the study, adaptation, and reinterpretation of existing buildings. Oxman (1994) characterised precedent knowledge as a structured resource in which design issues, spatial concepts, and formal solutions are linked in memory, available for cross-contextual retrieval and reuse. Case-based reasoning (CBR) formalises this practice computationally: Aamodt and Plaza (1994) describe a four-stage cycle (retrieve, reuse, revise, retain) in which past cases serve as structured starting points for solving new problems. The framework presented in this paper operationalises the first two stages at corpus scale, retrieving the most similar precedent from 80,000 floor plans and reusing it through geometric adaptation; the revise and retain stages are deferred to future work.

In computational floor plan generation, the dominant response has been synthesis: training a model to produce layouts from constraint specifications. Graph2Plan (Hu et al., 2020), House-GAN (Nauata et al., 2020), and HouseDiffusion (Shabani et al., 2023) represent successive steps in this trajectory, from graph neural networks to diffusion-based generation, each encoding design knowledge implicitly in learned weights. More recent work extends this axis with language model guidance (LayoutGPT, Feng et al., 2023; FloorPlan-Llama, Yin et al., 2025).

Retrieval-based approaches are fewer. Eisenstadt et al. (2019) combine convolutional features with case-based reasoning to retrieve and vary floor plans from a curated library. This is the closest prior work to the present framework, though it operates at a smaller corpus scale and does not treat the precedent link as an explicit output property. The framework presented here takes a non-parametric position: rather than memorising the corpus in model weights, it keeps plans as a searchable index and returns an actual precedent as output. This makes it the spatial design instance of retrieval-augmented generation (Lewis et al., 2020), in which the source corpus remains legible and traceable where synthesis dissolves it.

The research gap follows from this. No existing approach treats a large precedent corpus as directly retrievable and adaptable, with the legibility of the precedent connection as a designed output property. Precedent theory and CBR establish the value of such a resource but stop short of operationalising it at scale; synthesis methods generate plans but sever the link to specific human-designed antecedents; and retrieval approaches to date have operated on curated libraries with learned representations.

## Framework

To make a precedent corpus directly usable for design, three conditions must hold: a query boundary must find its true spatial neighbours, a neighbour must be reshaped to the query without destroying its spatial logic, and the result must be habitable. The framework's four stages address these in turn — descriptor encoding, retrieval, geometric adaptation, and geometry-aware refinement (Figure 1).

### Dataset and Sub-Objectives

The framework operates on the RPLAN corpus (Wu et al., 2019), a dataset of 80,791 annotated residential floor plans from real apartment buildings. Plans are represented as structured JSON files containing boundary polygon, entrance location, and room polygons annotated with type labels across ten categories (living room, master bedroom, kitchen, bathroom, dining room, child bedroom, study, second bedroom, balcony, storage). The corpus represents single-storey apartment layouts, predominantly from Chinese residential construction. This typological scope is relevant to the evaluation: plan morphology, room proportions, and programmatic conventions reflect this context, and results should be interpreted accordingly.

The two sub-objectives introduced in the Introduction map to specific metrics. SO1 (retrieval quality) is assessed by the distribution of descriptor dis-tances between each query and its closest distinct precedent, reported rather than thresholded; retrieval latency, targeting under 100 ms, is reported alongside as a condition for interactive use rather than a measure of quality. SO2 (adaptation fidelity) is assessed by a composite adaptation score between 0 and 1, targeting above 0.80, which combines three checks on the adapted plan: whether the entrance lands on the correct wall, how closely room areas match the source plan, and how closely room proportions do (see Evaluation Methodology). The entrance check is also reported on its own, targeting above 0.95. SO3 (designer utility) requires a structured user study and is deferred to future work. The 0.80 and 0.95 targets are indicative acceptance levels set a priori to interpret the results, not thresholds derived from a downstream design task.

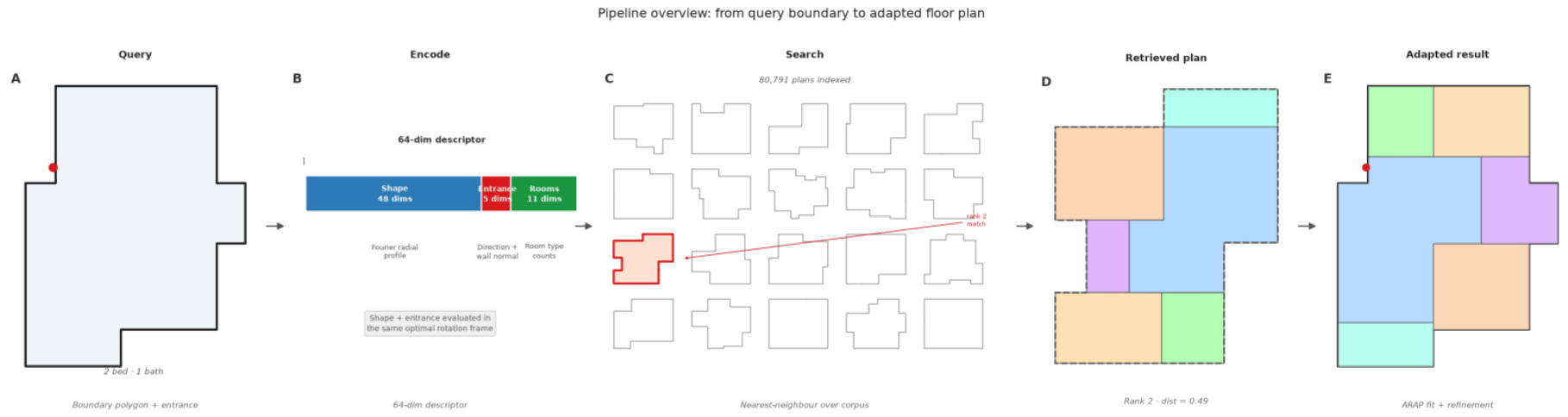

**Figure 1.** System overview, left to right. (A) Query — user-drawn boundary with entrance (red) and target programme (2 bed, 1 bath). (B) Encoding — 64-dimensional descriptor: 48-coefficient Fourier boundary signature, 5 entrance values, and 11-value room histogram. (C) Search — nearest-neighbour retrieval over 80,791 plans returns ranked precedents (rank 2 highlighted, selected by the designer). (D) Retrieved plan in native orientation (rank 2, distance 0.49). (E) Adapted result — fitted to the query boundary by ARAP deformation and refinement.

Replicability: the retrieval index is deterministic given the same dataset, as the descriptor pipeline contains no learned parameters. The ARAP adaptation algorithm is likewise deterministic. Full replication requires access to the RPLAN corpus (available by request from Wu et al., 2019) and the open-source pipeline implementation. Making 80,000 plans searchable by spatial similarity requires first reducing each to a comparable numeric signature — the descriptor developed next.

## Descriptor Design

Each plan is encoded as a 64-dimensional descriptor concatenating three sub-descriptors: shape (48 complex), entrance (5), and room composition (11).

Shape descriptor (48 complex coefficients). The centroid of the boundary is taken as the mean of its vertices, and 256 rays are cast at uniform angles, sampling the boundary radius by linear interpolation between the vertices bracketing each ray (Figure 2A). This yields a 256-sample signal $r(\theta)$ — centroid-to-boundary distance per direction — normalised by its mean to remove plan size (Figure 2B). Its discrete Fourier transform (Zhang & Lu, 2002) gives complex coefficients where frequency $k$ counts boundary oscillations per rotation: $k=1$ marks elongation, $k=4$ rectangularity, higher $k$ finer notches. Coefficients $k=1–48$ are retained, discarding high frequencies to give a smooth approximation robust to minor vertex-level variation (Figure 2C–D).

The descriptor keeps magnitude and phase. Magnitude is rotation-invariant — it encodes shape regardless of orientation. Phase encodes orientation: rotating the boundary by $\alpha$ shifts coefficient $k$'s phase by $k\alpha$, as $F_{rotated}[k]=F[k]\cdot e^{-ik\alpha}$. Plans therefore compare on shape (magnitude) independently of orientation, and a stored plan can be re-oriented by a single multiplication, enabling the rotation-aware comparison used in retrieval.

Entrance descriptor (5 dimensions). Five values encode the entrance: the unit direction from centroid to entrance midpoint $[\cos \varphi, \sin \varphi]$, marking which side of the plan the door is on; the outward wall normal $[\cos \theta, \sin \theta]$, marking which way it faces; and a normalised radial distance $[r/\bar{r}]$ — centroid-to-entrance distance over the mean boundary radius. The direction and normal rotate together under any plan rotation, so a match requires both to agree simultaneously, constraining the alignment angle more tightly than either alone; the radial term is rotation-invariant and weighted at 0.3×.

Room composition descriptor (11 dimensions). A normalised histogram of room counts across the ten room types plus total count, each normalised by a type-specific maximum and clamped to [0, 1].

Absolute position is excluded throughout: computed relative to the centroid, the descriptor is scale- and translation-invariant, comparing plans on geometry rather than raw coordinates. The descriptor therefore captures geometric similarity — boundary shape and entrance configuration — together with programmatic similarity in room composition. It does not encode circulation, environmental orientation, structure, accessibility, or regulatory context, so retrieved plans are similar in these specific respects rather than architecturally similar in a broader sense.

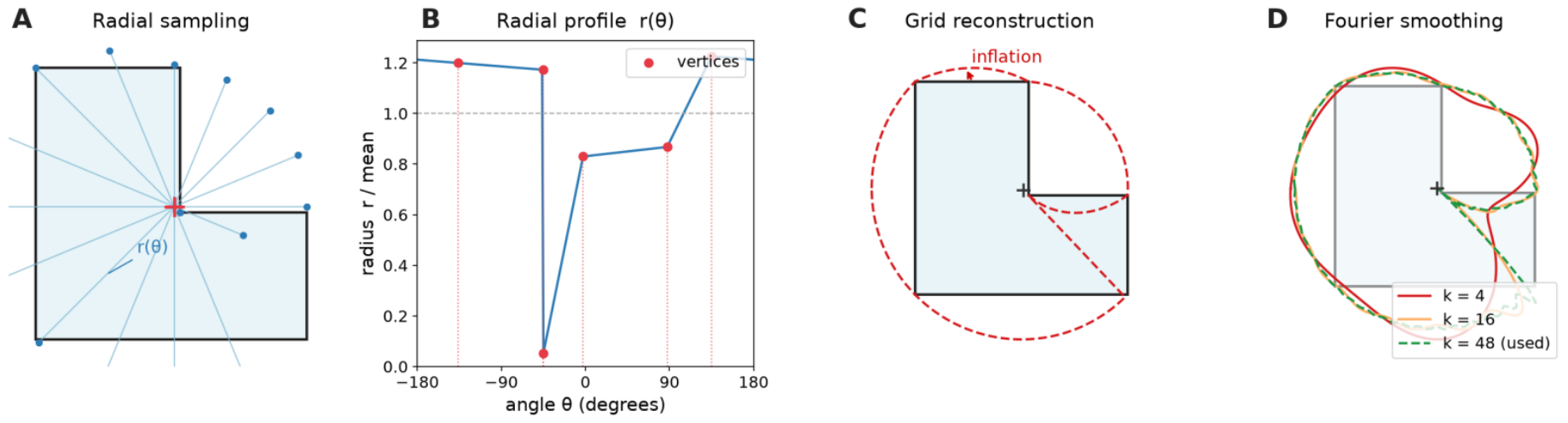

**Figure 2.** Shape descriptor construction on a synthetic L-shaped plan. (A) 256 rays cast from the centroid sample the boundary radius. (B) The resulting radial profile $r(\theta)$ normalised by its mean; red marks polygon vertices. (C) Angular sampling inflates concave regions. (D) Reconstruction with $k = 4$, 16 and 48 coefficients; the descriptor keeps $k = 1–48$ (green).

## Retrieval and Experimental Setup

Evaluating retrieval quality provides a joint test of descriptor encoding and distance metric: if the encoding accurately captures boundary shape and entrance geometry, similar plans will cluster in descriptor space; if the distance metric correctly ranks that space, the closest distinct results will be geometrically coherent matches. The two cannot be separated in practice — a well-designed metric over a poor encoding, or a rich encoding with a misaligned metric, will both produce low-quality retrievals.

To evaluate both simultaneously, an index was constructed containing all 80,791 plans in RPLAN, each encoded using the pipeline described above. Each plan is then used as a query against the full index (see Evaluation Methodology).

The distance between a query and an indexed plan combines three partial distances. Room composition does not depend on orientation; entrance and shape do, and are computed in sequence, because the rotation found for the entrance fixes the frame in which shape is compared:

Room composition. Euclidean distance between the two normalised room-count histograms.

Entrance alignment (computed first). Because the two vector components of the entrance descriptor rotate together under any plan rotation, the rotation that best aligns the indexed plan's entrance with the query's can be solved analytically, yielding an optimal angle $\alpha^*$ and a binary mirror flag in closed form. The entrance distance is measured at $\alpha^*$.

Shape distance (computed second, using $\alpha^*$). Only then is shape compared: the indexed plan's shape coefficients are rotated by $\alpha^*$ (and mirrored where flagged) — $F_{db}[k] \cdot e^{-ik\alpha}$ — before being compared with the query's. Shape is therefore always assessed in the orientation that best aligns the entrances, not the orientation that would best match shape alone; a plan cannot score well on shape in an orientation that misplaces its entrance. The same $\alpha^*$ and mirror flag later orient the retrieved plan for adaptation.

The three distances are summed with equal weights (1.0 / 1.0 / 1.0) and all plans ranked; the closest precedent (rank-1) is passed to the adaptation pipeline (Figure 3).

## Geometric Adaptation

After retrieval, the selected plan is adapted to the query boundary through an As-Rigid-As-Possible (ARAP) deformation pipeline (Sorkine et al., 2007). ARAP minimises local rotational distortion while satisfying prescribed boundary constraints, preserving spatial relationships between rooms — adjacency, local orientation, and proportional scale — while fitting the plan to a new boundary. The pipeline proceeds in four steps:

Alignment. The retrieved plan is rotated and optionally mirrored by the angle $\alpha^*$ from retrieval, then mapped to the target frame by a uniform similarity transform (scale, rotation, translation) so that source and target entrance midpoints

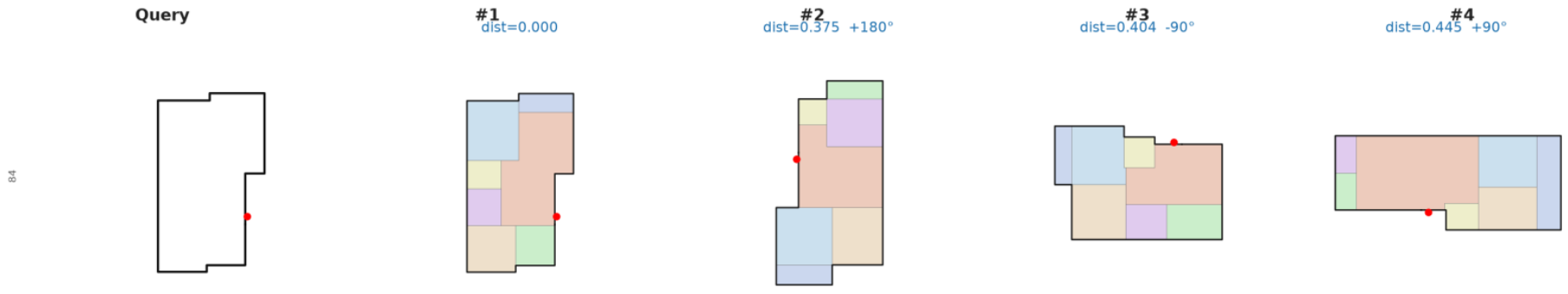

**Figure 3.** Retrieval validation. For three query boundaries (left column, shown as boundary and entrance only), the four nearest precedents from the 80,791-plan corpus. The top match (#1) is the query plan itself, recovered at distance 0.000 — confirming that the descriptor and distance metric identify the correct plan — followed by the nearest distinct neighbours, each in its distance-minimising orientation with retrieval distance annotated.

and wall directions coincide and the plan area matches the target boundary.

ARAP solve. Room polygons are tessellated into a shared vertex-edge mesh in which walls shared between adjacent rooms map to shared vertices, preserving adjacency throughout deformation. Perimeter vertices are pinned to their nearest point on the target boundary, and ARAP is solved iteratively (20 iterations), alternating per-vertex rigid-rotation fitting with a global linear solve; interior vertices settle to satisfy both the pinned boundary and the rigidity objective.

Rectification. ARAP introduces shear in originally axis-aligned walls. A rectification step restores rectilinearity by snapping vertices joined by originally vertical or horizontal edges to a common coordinate, clustering within a tolerance proportional to the plan diagonal.

Room reconstruction and fill. Non-living rooms are rebuilt as axis-aligned bounding boxes positioned at their deformed centroids but dimensioned from the pre-ARAP reference, preventing boundary-pull from inflating sizes; overlaps are resolved by area priority and rooms grown to the nearest wall then clipped. Balconies, whose narrow geometry loses priority in packing, are reinserted by clipping their deformed polygon to the remaining space. Hallways are absorbed into the common area, and the living area is set to the boundary minus all placed rooms — guaranteeing full coverage with no gaps.

A good adaptation preserves three properties: room adjacencies are maintained, local room proportions are approximately preserved, and the result fully covers the boundary without gaps or overlaps.

## Geometry-Aware Refinement

The deterministic adaptation pipeline guarantees full boundary coverage, but that guarantee conceals defects: because the living area absorbs whatever space remains (in the room reconstruction and fill step), a room that falls short of the perimeter, one smaller than its programme requires, or one carrying an uninhabitable sliver leaves no visible gap in the drawing — yet each is a flaw in the plan.

An initial attempt to have a vision-language model (VLM) diagnose these defects from a rendered plan failed: a small VLM cannot read metric, localised facts (which room, which side, how large) off a low-resolution raster. The refinement stage inverts this. A geometry oracle measures each spatial fact exactly, in millimetres: room areas and minimum dimensions against size standards, clearances between room faces and their neighbours or the boundary (treating the living filler as transparent, so concealed slivers surface), uninhabitable protrusions, and misaligned shared walls. These are combined into a ranked list of typed, located defects. Where a defect admits a mechanical correction, the wall movement is computed from the measured distance and applied to a sandboxed copy, admitted only if it preserves four invariants (boundary containment, no new overlap, no previously compliant room broken, unchanged adjacency), so the refiner cannot introduce a regression by construction. The VLM enters only as a paired-preference judge: shown the plan before and after a change, it reports which is the better apartment, and the change is reverted if it prefers the original.

Because each correction is admitted only under the invariant guard, refinement completes the pipeline's promise: an adaptation that is not only geometrically coherent but spatially habitable (see Evaluation).

## Evaluation

### Evaluation Methodology

The pipeline was evaluated on the first 100 plans in the RPLAN corpus by plan ID, a convenience sample rather than a random or stratified draw; the results are read as indicative of pipeline behaviour on this subset (see Discussion). Each plan was submitted as a query with its boundary, entrance, and own room counts, the last standing in for a designer's programme. Because every query is in the index, the closest match is always the query plan or an exact duplicate at distance 0.000, a first validation check that the descriptor and metric identify the correct plan (Figure 3). The adaptation source is therefore the rank-2 result, the closest distinct precedent, and the adapted plan was scored against three quality metrics. Nine queries have a rank-2 match at distance 0.000 (exact duplicates, including four where the tie placed the query plan itself at rank 2); results are reported with and without them.

**Entrance alignment** (weight 0.35): binary score of 1.0 if the room closest to the query entrance position shares at least 10mm of edge with the target boundary polygon, 0.0 otherwise.

**Relative area ratio** (weight 0.35): for each non-living, non-balcony room, $\min(A_adapted / A_source, A_source / A_adapted)$, where $A_source$ is the room area before ARAP. Mean across all rooms in the adapted plan. Measures how well ARAP preserves room proportions under deformation.

**Aspect ratio fidelity** (weight 0.30): for each non-living room, $1 - |AR_adapted - AR_source| / \max(AR_adapted, AR_source)$, where AR is the bounding box

aspect ratio. Mean across all rooms. Measures shape fidelity of individual rooms.

Total score = $0.35 \cdot \text{entrance} + 0.35 \cdot \text{area ratio} + 0.30 \cdot \text{aspect ratio}$, in $[0, 1]$. The weights are heuristic: entrance alignment and area preservation are weighted equally, as the two properties most consequential for habitability, and aspect-ratio fidelity slightly lower, as a secondary shape criterion. Principled calibration of these weights is left to future work.

On retrieval quality (SO1), the rank-2 retrieval distance across the 100 queries had mean 0.390 (SD = 0.252, range 0.000–0.990), spanning exact duplicates to geometrically dissimilar plans; the nine exact-duplicate matches provide an upper-bound reference for adaptation quality. Retrieval is fast enough for interactive use: encoding a query and scanning the full corpus took 73 ms on average (SD 2 ms) on an Apple M-series laptop, within the 100 ms target.

## Adaptation Fidelity

Addressing SO2, the pipeline completed without errors across all 100 query plans. Entrance alignment was 1.00 on 99 of 100 plans; the single failure (Q64, retrieval distance 0.571) reflects a case where the adapted room arrangement does not reach the entrance wall after deformation — an isolated failure below the ≈0.70 range where degradation becomes systematic.

Mean total adaptation score was 0.883 (SD = 0.071): 90 of 100 plans scored $\geq 0.80$ and 98 of 100 scored $\geq 0.70$ (Table 1, Figure 4A). Excluding the nine distance-0 matches, the mean was 0.875 (SD = 0.070), with 81 of 91 plans $\geq 0.80$. Area ratio (mean 0.808, SD = 0.101) was the primary source of score variance; ARAP preserves entrance alignment and approximate room shape more reliably than exact room area when boundary geometries differ substantially in aspect ratio or concavity.

Retrieval distance was predictive of adaptation quality. Plans with exact-duplicate matches (distance = 0.000, $n = 9$) scored between 0.916 and 0.985. Plans with distances above 0.70 showed consistent degradation, particularly in area ratio, reflecting the limits of ARAP when source and target plan morphologies differ strongly (Figure 4B). This motivates a distance-based confidence threshold: when the retrieval distance exceeds a calibrated value (approximately 0.70 in this evaluation), the adapted plan is surfaced to the designer as a lower-confidence starting point requiring more substantial modification. The value of approximately 0.70 is read from the distribution in Figure 4B, where area-ratio degradation becomes systematic, rather than optimised against a downstream criterion; it is offered as an operational heuristic to be calibrated per deployment.

The per-plan component breakdown (Figure 4C) shows entrance alignment contributing uniformly, while area ratio and aspect ratio are the sources of variance, both declining with retrieval distance.

| Metric | Mean | SD | Min | Med | Max |
| --- | --- | --- | --- | --- | --- |
| Total | 0.883 | 0.071 | 0.456 | 0.890 | 0.985 |
| Entrance alignment | 0.990 | 0.099 | 0.000 | 1.000 | 1.000 |
| Area ratio | 0.808 | 0.101 | 0.426 | 0.825 | 0.973 |
| Aspect ratio | 0.845 | 0.091 | 0.531 | 0.861 | 0.992 |

**Table 1.** Adaptation quality metrics across 100 RPLAN queries

## Refinement

Sixty of the 100 adapted plans were submitted to the geometry-aware refiner. It improved 20% (12 plans), left 62% (37) unchanged where no correction was warranted, declined to act on 17% (10) where the only available correction would violate an invariant, and made a neutral change to 2% (1); no plan regressed on any criterion.

Three worked examples show how refinement behaves across the quality range. Figure 5 illustrates the complete pipeline — retrieval, alignment, ARAP adaptation, and geometry-aware refinement — for three plans of different qualities. Each row shows: the query boundary with entrance marked; the retrieved plan in its own coordinate frame, annotated with retrieval distance and optimal rotation; the similarity-aligned plan prior to ARAP; the ARAP-adapted result with its score; and the refined result with the corrections applied.

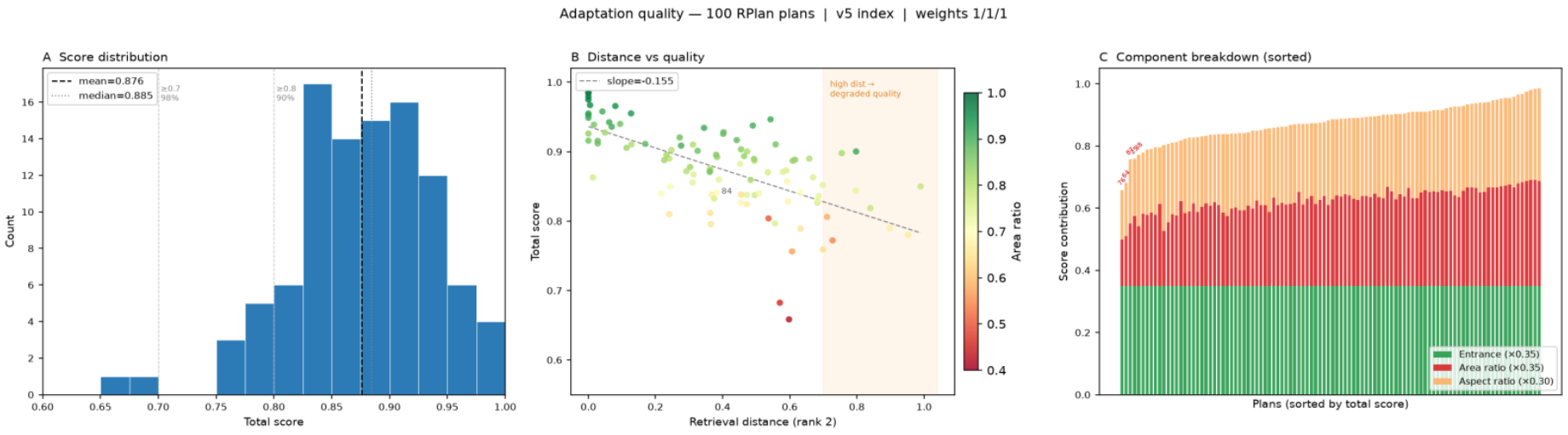

**Figure 4.** Adaptation quality across 100 queries. (A) Distribution of total adaptation scores. (B) Retrieval distance versus total score, colour-coded by the area-ratio component, showing a systematic quality decrease above distance ≈ 0.7 and motivating a confidence flag for high-distance retrievals. (C) Per-plan score-component breakdown, sorted by total score.

The three cases trace a consistent relationship between retrieval distance, adaptation quality, and the refinement effort required. At high quality (Q12, total = 0.949, dist = 0.241), the retrieved plan is closely matched and ARAP preserves room proportions well (area ratio 0.939); refinement makes a single correction, bringing the balcony flush with the boundary. At medium quality (Q11, total = 0.892, dist = 0.383), a larger boundary mismatch reduces the area ratio to 0.826, and refinement applies two corrections to close residual gaps at the balcony. At low quality (Q56, total = 0.792, dist = 0.897), source and target morphologies differ substantially — area ratio falls to 0.682 — and refinement makes three corrections across the balcony, master bedroom, and second bedroom; the adapted plan remains a lower-confidence starting point that ARAP alone cannot fully resolve. Entrance alignment is 1.00 across all three cases. The progression shows that as retrieval distance grows, adaptation quality declines and more refinement is required — and that refinement acts only where the deterministic adaptation leaves a measurable defect.

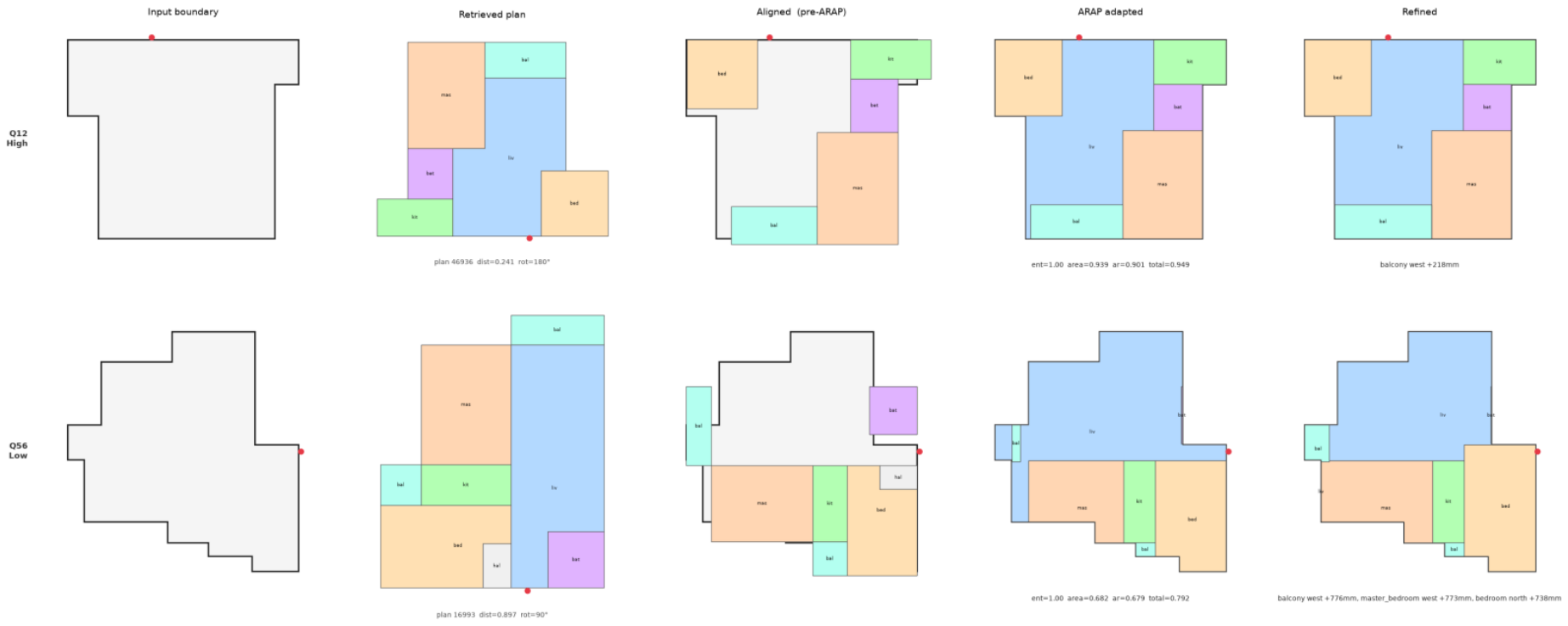

**Figure 5.** Full-pipeline examples across three quality tiers. Each row: query boundary | retrieved plan | aligned pre-ARAP | ARAP adapted (with score) | refined (with corrections applied). As retrieval distance increases from top to bottom, adaptation quality declines and the number of refinement corrections rises.

## Discussion

In terms of positioning, the framework occupies a distinct place within computational floor plan design. Synthesis models, whether GAN-based, diffusion-based, or graph neural network-based, produce outputs whose relationship to the training corpus is statistical and opaque. Shape grammars produce outputs whose relationship to existing buildings is incidental, governed by rule application rather than precedent recovery (Stiny, 1980; Stiny & Gips, 1971). Space syntax provides analytical tools for understanding how existing spaces work (Hillier & Hanson, 1989; Penn, 2003), but not generative tools for producing new configurations from existing ones. The precedent-retrieval approach instead treats the corpus as a structured knowledge base whose cases are the primary generative resource, not raw material for training. This has practical implications for design workflow: because each retrieved plan is a real human-designed precedent, its qualities (spatial proportions, room adjacency, circulation logic) can be examined, discussed, and evaluated in design terms, not only in metric terms, and the designer engages directly with prior human design decisions rather than with an output related to them only statistically.

On designer agency, the framework is designed to structure rather than replace the designer's role. Retrieval surfaces ranked alternatives from which the designer selects; adaptation produces a fitted version to modify, reject, or accept as a starting point. The computational contribution is scope and speed, making 80,000 precedents searchable and adaptable in real time, while the evaluative judgments (which precedent is relevant, which adaptation is spatially promising) remain with the designer. This reflects Lubart's (2005) model of human-AI collaboration and the principle that effective augmentation keeps human judgment legible within the computational process (Amershi et al., 2019; Weber et al., 2024). The designer's curatorial role is not a concession to preference but a structural feature of precedent-based design: selecting and evaluating retrieved cases are themselves design acts. These claims concern how the framework positions the designer; whether it delivers this agency in practice is for the deferred designer study (SO3) to test.

Several limitations bear noting. The RPLAN corpus represents a specific typological context (single-storey apartment layouts from Chinese residential construction), and the descriptor's generalisation to other typologies such as townhouses, multi-storey units, or non-residential layouts has not been tested. The descriptor captures geometric and programmatic similarity only; circulation, environmental orientation, structure, accessibility, and regulatory context are not represented, so retrieval relevance is defined narrowly and should not be read as architectural similarity in a broader sense. Retrieval quality is also evaluated with the same descriptor distance used for ranking, and with corpus plans serving as both queries and candidates; an independent measure of retrieval relevance, together with evaluation on genuinely novel boundaries such as hand-drawn queries or a different corpus, is needed to confirm it and is planned. The 100-plan evaluation set is a sequential convenience sample rather than a random or stratified draw from the 80,791 plans, and includes nine exact-duplicate matches, which raise the mean total score from 0.875 to 0.883; a larger, stratified sample with duplicates removed would give more robust estimates. ARAP adaptation performs well for rectilinear and near-rectilinear boundaries but degrades for strongly non-convex geometries, where a topology-preserving strategy would be more appropriate. The framework has also not yet been evaluated with designers (SO3).

Future work follows three directions. First, the geometry-aware refinement stage detects compliance and habitability defects but currently corrects only positional gaps; extending its repertoire to these classes and grounding room-size standards in a regulatory framework such as the Victorian apartment design standards would turn detection into a full quality gate. Second, addressing SO3, a user study is planned. The framework is deployed as a browser-based prototype in which a user draws a boundary, marks an entrance, sets programme requirements, and browses ranked retrievals for real-time adaptation; developing it into a fuller design environment would let practitioners assess how such a tool fits their workflows, the spatial quality of its outputs, and the design judgments it elicits. Third, the retrieval-and-adaptation logic extends to multi-residential floor plate composition, where an agentic approach would orchestrate multiple unit-level retrievals into a coherent configuration, a qualitatively different scale of operation and the subject of ongoing development.

# Conclusion

This paper has presented a framework for precedent-based residential floor plan design that retrieves spatially and programmatically similar plans from a large corpus and adapts them geometrically to novel user-drawn boundaries. Rather than synthesising spatial layouts statistically, it preserves and transforms specific instances of human design knowledge, maintaining a legible connection between computational output and design precedent.

The 64-dimensional descriptor — combining Fourier-based boundary shape, entrance position, and room composition — enables rotation-aware retrieval with no learned parameters over 80,000 plans at interactive speed (73 ms). The pipeline fits retrieved plans to new boundaries with a mean adaptation score of 0.883 (90/100 plans score at or above 0.80), preserving entrance alignment in 99/100 cases, producing spatially coherent results that are viable starting points for design development.

The broader argument of the paper is that the synthesis paradigm, for all its generative power, does not preserve a form of design knowledge specific to precedent: the ability to trace a proposal back to its spatial antecedents, to ask which buildings it resembles and why, and to exercise curatorial judgment over a field of historically grounded alternatives. Retrieval-based approaches complement synthesis rather than competing with it, occupying a position particularly well suited to the early stages of design, where the designer's spatial judgment is most active and most in need of structured support.

**Aknowledgements** This research is supported by Building 4.0 CRC. The support of the Commonwealth of Australia through the Cooperative Research Centre Programme is acknowledged. The authors would also like to acknowledge Lendlease, as industry partners.